\documentclass[aps,prb,10pt,superscriptaddress,twocolumn,nofootinbib,floatfix]{revtex4-2}
\usepackage{graphicx}
\usepackage{bm}
\usepackage{textcase}
\usepackage{amsmath,amsfonts,amssymb}
\usepackage{mathrsfs}
\usepackage{array,booktabs}
\usepackage{xcolor}
\usepackage[colorlinks=true,linkcolor=blue,citecolor=blue,urlcolor=blue]{hyperref}
\newcommand{\EC}{E_{\mathrm C}}
\newcommand{\lb}{\ell}
\newcommand{\Pf}{\mathrm{Pf}}
\newcommand{\APf}{\mathrm{APf}}
\newcommand{\Aset}{\mathcal A}
\newcommand{\Bset}{\mathcal B}
\newcommand{\Cset}{\mathcal C}
\newcommand{\vtx}{\mathcal V}

\begin{document}
\raggedbottom
\clubpenalty=9999
\widowpenalty=9999
\brokenpenalty=9999
\title{Landau-level mixing and Pfaffian pairing in multicomponent quantum wells}
\author{Wenchen Luo}\email{luo.wenchen@csu.edu.cn}
\affiliation{School of Physics, Central South University, Changsha, China 410083}
\author{Muaath Abdulwahab}\email{muaamok@gmail.com}
\affiliation{School of Physics, Central South University, Changsha, China 410083}
\date{\today}

\begin{abstract}
We extend the combined screening and perturbation treatment of Landau-level mixing (LLM) to multicomponent quantum wells. Screening is formulated as a tensor in component and subband transition space, and the resulting one-loop Hamiltonian retains the component dependence of the effective two- and three-body interactions. We apply this framework to the competition between Halperin 331 and Pfaffian states. In a two-component model of an experimentally studied wide GaAs quantum well, LLM shifts the Pfaffian-like window at $\nu=1/2$ toward weaker tunneling and enhances the total Pfaffian overlap, which remains above the anti-Pfaffian overlap. These findings are consistent with the experimental Pfaffian-parent interpretation. In prospective ZnO double quantum wells, where the larger effective mass leads to stronger LLM, we consider both components in the lowest orbital Landau level. We find that LLM enhances Pfaffian correlations and favors Pfaffian-like states over competing 331-like states at weaker tunneling. At a representative point, LLM also reduces the splitting within the Pfaffian triplet, although the gap to higher states decreases.
\end{abstract}
\maketitle

\section{Introduction}\label{sec:introduction}

At half filling, an internal layer or subband degree of freedom permits
competition between a two-component Halperin 331 state and a
single-component Moore--Read Pfaffian state~\cite{Halperin1983,MooreRead1991}.
The paired nature and non-Abelian excitations of the Pfaffian make
this competition of particular interest~\cite{ReadGreen2000,Nayak2008}.
Lowest Landau level states at $\nu=1/2$ were observed in
bilayer-like wide wells and in double quantum wells~\cite{Suen1992,Eisenstein1992}.
Tunneling, transverse confinement, and intercomponent interactions all
enter this competition. Earlier bilayer calculations show both the
importance of finite-size effects and the possibility of a paired state
at intermediate tunneling~\cite{Peterson2010,PetersonPapic2010,Papic2010,Zhu2016}.
Subband occupation and the transverse charge profile also affect the
competing correlations~\cite{Scarola2010}. A central question is
how this competition changes when the Landau level mixing (LLM) is strong i.e. 
virtual transitions outside the active
Landau levels appreciably renormalize the interaction.

The conventional LLM scale is the ratio of the Coulomb energy to the cyclotron 
energy, $\kappa=\EC/(\hbar\omega_c)$, with
$\EC=e^2/(4\pi\epsilon_0\epsilon_r\lb)$ and
$\lb=\sqrt{\hbar/(eB)}$, and $\omega_c=eB/m^*$. In a quantum
well, the relevant virtual
excitation energies also contain confinement, spin, and component
splittings. A single cyclotron gap does not specify all small energy
denominators. Perturbative treatments generate corrections beyond the
projected two-body interaction~\cite{Bishara2009,Peterson2013,Sodemann2013,Simon2013,Wooten2013},
while screening resums polarization processes~\cite{Aleiner1995}.
Studies of the single-component $5/2$ problem show that the competition
between the Pfaffian (Pf) and anti-Pfaffian (APf) depends on finite width, virtual levels, and the
order of the mixing expansion~\cite{RezayiSimon2011,Pakrouski2015,Rezayi2017,Herviou2023}.
This sensitivity motivates treating both nearby virtual excitations
and the residual corrections.
Our earlier work treated strong LLM in ZnO through screening and
studied its dependence on tilt, confinement, and the Landau-level
gap~\cite{Luo2016ZnO,Luo2016Tilt,Luo2017,Luo2021,Luo2022}.
The combined screening and perturbation method was then developed
for GaAs~\cite{Luo2024}.
Here we extend that method to an interacting active space with more
than one component. Using the dielectric-matrix description of
coupled layers and subbands, we retain the component structure in
both screening and the one-loop Hamiltonian: virtual lines carry component-dependent energies,
while exchange and normal-ordering contractions connect different
assignments of the external component labels. Building on the one-loop construction of Peterson and
Nayak~\cite{Peterson2013}, we obtain the effective two- and three-body
coefficients with these labels retained, including a normal-ordering
tensor with four component indices. The component-resolved effective Hamiltonian is the main
methodological result of this work.

We first apply the method to a wide GaAs well, testing the paired
parent-state interpretation suggested by experiment~\cite{Singh2024}.
We then study whether strong mixing can enhance Pfaffian pairing in
ZnO double wells where two-component correlations remain important. The method is formulated for multiple components;
the numerical evidence presented here concerns bilayers.
GaAs provides a test against a known experiment. ZnO has a larger
ratio $m^*/\epsilon_r$ and hence stronger mixing at a given field,
making it a useful setting for testing whether virtual transitions
can favor pairing. Even-denominator states have been observed in
MgZnO/ZnO electron systems~\cite{Falson2015,Falson2018,FalsonReview2018}; our double-well model
addresses a prospective geometry rather than those samples.

\section{Multicomponent screening and perturbation theory}\label{sec:method}

To make the degree of freedom clearly, we label a single-particle 
level by $(\alpha,m,n,s)$ in the double quantum wells systems, where
$\alpha$ is the layer, $m$ the transverse subband, $n$ the orbital
Landau level, and $s$ the physical spin. We use Greek letters such
as $\alpha,\beta,\gamma$ for layer indices throughout. The studied
Landau levels form the active space, denoted set $\Aset$, and are
treated by exact diagonalization (ED). We retain one spin-polarized 
Landau level in each layer. We denote the left and right layers by
$L$ and $R$, and label their active orbital levels LR00 for
$(n_L,n_R)=(0,0)$ and LR11 for $(n_L,n_R)=(1,1)$. The two digits
specify orbital Landau levels, not subbands or spins: both cases
use $(m_L,m_R)=(0,0)$ and physical spin $s=+$. Both layers remain
in the many-body Hilbert space as tunneling is varied.

The explicit one-loop coefficients below use localized orbitals and
component-conserving Coulomb vertices. Screening and loop propagators
use the same localized, noninteracting reference. At zero tilt its
single-particle energies are
\begin{equation}
 E_{\alpha m n s}=\frac{\hbar^2\pi^2(m+1)^2}{2m^*W_\alpha^2}
 +n\hbar\omega_c+v_\alpha+\frac{\sigma_s}{2}\Delta_Z,
 \label{eq:reference-energy}
\end{equation}
where $m,n=0,1,\ldots$, $\sigma_+=-1$, $\sigma_-=+1$, and
$\Delta_Z>0$ is the reference spin splitting. We use
$\Delta_Z=2\mu_B B$, where $\mu_B$ is the Bohr magneton and 
Land\'e factor $2$.
In the LR00 calculations below, spin is conserved,
only the lower branch is occupied, and the constant Zeeman shift
cancels from the contributing virtual excitation energies.
The offset $v_\alpha$ aligns the selected component levels at the
specified bias. Tunneling enters the final many-body Hamiltonian.
For balanced, degenerate active levels at active filling $1/2$, the
reference occupation is $1/4$ per component; levels below and above
them have occupations one and zero, respectively.

Following Ref.~\cite{Luo2024}, divide the levels outside set $\Aset$ into
a nearby screening set $\Bset$ and a residual perturbative set $\Cset$.
For the selected active spin, define $E_{\mathrm{ref}}$ as the higher
of the two active energies. With $\mu=(\alpha,m,n)$ denoting an
orbital evaluated in that spin branch, use
\begin{align}
 d_\mu&=|E_\mu-E_{\mathrm{ref}}|,\notag\\
 \Bset&=\{\mu\notin\Aset:d_\mu\leq\Lambda_{\Bset}\},\notag\\
 \Cset&=\{\mu\notin\Aset:\Lambda_{\Bset}<d_\mu<\Lambda_{\Cset}\}.
 \label{eq:partition}
\end{align}
The orbital selection is applied to both spin branches of external
levels. The opposite-spin partners of the active orbitals belong to
$\Bset$. Their Zeeman shifts are retained in the response and loop
denominators. Thus the energy windows select orbitals, rather than a
fixed count of Landau levels. Table~\ref{tab:settings} gives the material
parameters and windows used here; additional numerical settings are
listed in Appendix~\ref{app:numerics}.

\begin{table}[tbp]
\caption{Parameters of the two-component models. The main applications
retain $(m_L,m_R)=(0,0)$ and $(n_L,n_R)=(0,0)$, with zero bias and
zero tilt. Both cutoffs are in units of $\EC$.}
\label{tab:settings}
\begin{ruledtabular}
\begin{tabular}{lcc}
 &GaAs&ZnO\\
\hline
$m^*/m_e$&0.067&0.30\\
$\epsilon_r$&12.9&8.50\\
$W$ (nm)&22--36&7.5\\
Representative $B$ (T)&11.0009&9\\
$\Lambda_{\Bset}/\EC$&1.50&1.05\\
$\Lambda_{\Cset}/\EC$&10&12
\end{tabular}
\end{ruledtabular}
\end{table}

Infinite square-well orbitals determine the transverse interaction
form factors. The tunneling amplitude $t$ is an independent effective
parameter; it is not calculated from the infinite square-well barrier.

\subsection{Coulomb interaction matrix elements}\label{sec:coulomb}

We write a transverse state as $i=(\alpha,m)$, with layer $\alpha$ and subband
$m$, and let $\varphi_i(z)$ be normalized. Coulomb scattering conserves
the component on each density line when interwell orbital overlap is
negligible. For $q=|\bm q|>0$, the Coulomb interaction matrix elements are
\begin{align}
 U_{ij;kl}(q)&=\frac{2\pi\EC\lb}{q}\,T_{ij;kl}(q),
 \notag\\
 T_{ij;kl}(q)&=\int dz\,dz'\,
 \varphi_i^*(z)\varphi_j(z)e^{-q|z-z'|}
 \notag\\[-2pt]
 &\hspace{17mm}\times\varphi_k^*(z')\varphi_l(z').
 \label{eq:thickness}
\end{align}
Thus $i,j$ belong to one component and $k,l$ to one component, but
the two density lines may belong to different components. The
$T_{ij;kl}$ are dimensionless and $U_{ij;kl}$ has units of energy times
area. Subband-changing transitions such as $(m,m')$ and $(m',m)$ are
distinct channels. The transverse integral is evaluated before the screening inversion.

A composite index $I=(i,j)=(\alpha;m,m')$ labels the density
$\varphi_{\alpha m}^*\varphi_{\alpha m'}$; the first entry is the outgoing
subband and the second is the incoming subband. With $J=(k,l)$,
$U_{I,J}=U_{ij;kl}$ is the matrix representation of the same tensor. For $M$ nonoverlapping components with $N_b$
subbands retained for screening in each component, the transition
space has dimension $M N_b^2$. These include virtual subbands, not
only those in the active many-body space.

For an infinite square well centered at $z_\alpha$ with width $W_\alpha$, a
normalized transverse orbital is
\begin{equation}
 \varphi_{\alpha m}(z)=\sqrt{\frac{2}{W_\alpha}}
 \sin\!\left[\frac{(m+1)\pi(z-z_\alpha+W_\alpha/2)}{W_\alpha}\right].
 \label{eq:square-well-orbital}
\end{equation}
This expression applies for $|z-z_\alpha|<W_\alpha/2$; the orbital vanishes
outside that interval. We use $m=0,1,\ldots$, as in Eq.~\eqref{eq:reference-energy}.
With $x=qW_\alpha$ and $\sigma_{m_1 m_2}=(-1)^{m_1-m_2}$, define
\begin{align}
 Q_{m_1 m_2}(x)&=-\frac{x}{x^2+\pi^2(m_1-m_2)^2}
\notag\\
 &\quad+\frac{x}{x^2+\pi^2(m_1+m_2+2)^2},\notag\\
 C_{m_1 m_2}(j)&=\delta_{m_1-m_2+j,0}+\delta_{m_1-m_2-j,0}
 \notag\\[-2pt]
 &\quad-\delta_{m_1+m_2+2+j,0}-\delta_{m_1+m_2+2-j,0}.
 \label{eq:well-Q}
\end{align}
Here $\delta$ is the Kronecker delta and $m_{1\ldots4}=0,1,\ldots$.
Expanding the orbital products into cosines and splitting the
integral at $z=z'$ gives

\begin{align}
 &T_{(\alpha;m_1,m_2),(\alpha;m_3,m_4)}(q)\notag\\
 &\quad=Q_{m_1 m_2}(x)Q_{m_3 m_4}(x)
 \bigl[-1-\sigma_{m_1 m_2}\sigma_{m_3 m_4}
 \notag\\[-2pt]
 &\hspace{24mm}+e^{-x}(\sigma_{m_1 m_2}+\sigma_{m_3 m_4})\bigr]
 \notag\\
 &\quad+\frac{x C_{m_1 m_2}(m_3-m_4)}{x^2+\pi^2(m_3-m_4)^2}
 -\frac{x C_{m_1 m_2}(m_3+m_4+2)}{x^2+\pi^2(m_3+m_4+2)^2}.
 \label{eq:intralayer-closed}
\end{align}
For two disjoint wells with $z_\alpha<z_\beta$, let $D_{\alpha\beta}=z_\beta-z_\alpha$.
The interwell result factorizes as
\begin{align}
 &T_{(\alpha;m_1,m_2),(\beta;m_3,m_4)}(q)\notag\\
 &\quad=e^{-qD_{\alpha\beta}}A_\alpha^{m_1 m_2}(q)A_\beta^{m_3 m_4}(-q),
 \notag\\
 A_\alpha^{m_1 m_2}(q)
 &=Q_{m_1 m_2}(qW_\alpha)
 \bigl[e^{-qW_\alpha/2}-\sigma_{m_1 m_2}e^{qW_\alpha/2}\bigr].
 \label{eq:interlayer-factorized}
\end{align}
The well ordering fixes the signs in Eq.~\eqref{eq:interlayer-factorized};
the reverse ordering follows by exchanging the two density pairs.
These results include unequal well widths and off-diagonal subband
transitions. Values at $q=0$ are defined by continuity:
$A_\alpha^{m_1 m_2}(0)=\delta_{m_1, m_2}$ and $T_{I,J}(0)=\delta_{m_1, m_2}\delta_{m_3, m_4}$.

For the ground-subband intrawell density, the expansion is
\begin{equation}
 T_{(\alpha;0,0),(\alpha;0,0)}(q)
 =1-qW_\alpha\left(\frac13-\frac{5}{4\pi^2}\right)+O(q^2W_\alpha^2).
 \label{eq:ground-thickness-limit}
\end{equation}
For disjoint centered ground-state profiles the interwell expansion
is $T_{(\alpha;0,0),(\beta;0,0)}(q)=1-qD_{\alpha\beta}+O(q^2)$.
Their relative-density combination yields the finite charging
coefficient used in Sec.~\ref{sec:charge}.

\subsection{Tensor screening}

We use the dielectric-matrix formulation for coupled layers and
subbands~\cite{DasSarmaMadhukar1981,DasSarma1984}. Virtual
particle--hole excitations involving set $\Bset$ are treated in
the static random-phase approximation (RPA). For the localized
single-particle reference of Eq.~\eqref{eq:reference-energy}, the
noninteracting polarization associated with a density transition $(i,j)$ is
\begin{equation}
 \chi_{(i,j)}^{0,\Bset}(q)=\frac{1}{2\pi\lb^2}
 \sum_{n,n',s}^{(\Bset)}
 \frac{f_{i n s}-f_{j n' s}}{E_{i n s}-E_{j n' s}}
 |F_{nn'}(-\bm q)|^2.
 \label{eq:polarization-diagonal}
\end{equation}
Here $f_{i n s}$ is the reference occupation and $F_{nn'}$ is the
Landau-level form factor. The superscript $(\Bset)$ includes only transitions
$\Bset\leftrightarrow\Aset$, $\Bset\leftrightarrow\Bset$, and
$\Bset\leftrightarrow\Cset$: at least one of the two single-particle
levels belongs to $\Bset$. All transitions within
$\Aset\cup\Cset$, including $\Aset\leftrightarrow\Cset$ and
$\Cset\leftrightarrow\Cset$, are excluded from this polarization.
Screening integrates out $\Bset$ while retaining $\Aset\cup\Cset$.
The remaining $\Cset$ states are then eliminated perturbatively,
leaving the interacting space $\Aset$ for exact diagonalization.
The spin $s$ is conserved
along the particle--hole pair. Equal-occupation pairs do not
contribute. With this convention an
occupied-to-empty transition gives a negative contribution to
$\chi^{0,\Bset}_{(i,j)}$.

The two density vertices of a bubble have reversed indices, so the
four-index polarization is
\begin{equation}
 \mathsf X^{0,\Bset}_{ij;kl}(q)
 =\chi_{(i,j)}^{0,\Bset}(q)\delta_{il}\delta_{jk}.
 \label{eq:polarization}
\end{equation}
Summing the bubble series gives
\begin{equation}
 U^{\mathrm{scr}}_{ij;kl}
 =U_{ij;kl}+\sum_{uv}U_{ij;uv}\chi_{(u,v)}^{0,\Bset}
 U^{\mathrm{scr}}_{vu;kl},
 \label{eq:tensor-dyson-reversed}
\end{equation}
where all quantities are evaluated at the same momentum $q$.
To represent the dielectric tensor as a matrix, combine
$(i,j)$ into the row index $I$ and $(k,l)$ into the column index
$J$, so that $\epsilon^{\Bset}_{I,J}=\epsilon^{\Bset}_{ij;kl}$.
Matrix multiplication and inversion act on these ordered-pair indices.
The dielectric matrix and screened interaction are then
\begin{align}
 \epsilon^{\Bset}_{ij;kl}(q)
 &=\delta_{ik}\delta_{jl}
 -U_{ij;lk}(q)\chi_{(l,k)}^{0,\Bset}(q),
 \notag\\
 \bm U^{\mathrm{scr}}(q)
 &=\bm\epsilon_{\Bset}^{-1}(q)\bm U(q),
 \qquad
 \bm\epsilon_{\Bset}=\bm 1-\bm U\bm{\mathsf X}^{0,\Bset}.
 \label{eq:matrix-screening}
\end{align}
The inverse is taken over the full space of component and subband
pairs, with the restricted polarization above. Its projection onto
external states in $\Aset\cup\Cset$ supplies the screened
vertices for the residual perturbation. Both material calculations use the static response of this localized,
$t=0$ reference, followed by exact diagonalization at finite $t$.
Thus the polarization is held fixed as tunneling is varied. The bubble
sum treats the selected polarization processes in RPA. 
In the single-subband limit the
transition-space matrix reduces to the usual coupled-layer dielectric
matrix. For a reference with mixed orbital components, the
polarization must retain interference between orbital amplitudes
in the density vertices~\cite{Perkovic2026}.

\subsection{Screened interaction on the torus}

Projecting the screened interaction onto torus orbitals gives
\begin{equation}
 V_{43;21}^{\alpha\beta}
 =\frac{\EC}{N_\phi}\sum_{\bm q\ne0}
 \frac{[\bm\epsilon_{\Bset}^{-1}(\bm q)\bm T(q)]_{P,Q}}{q\lb}
 \mathcal M_{41}(\bm q)\mathcal M_{32}(-\bm q),
 \label{eq:torus-screened-vertex}
\end{equation}
where $P=(\alpha;m_4,m_1)$, $Q=(\beta;m_3,m_2)$, and
$\mathcal M_{rs}(\bm q)=\langle n_r,k_r|
e^{i\bm q\cdot\bm r}|n_s,k_s\rangle$.
The indices $m_r,n_r,k_r$ label the subband, Landau level, and
guiding center of leg $r$. Here $N_\phi$ is the number of magnetic flux quanta through the
torus, equal to the guiding-center degeneracy of each Landau level.
The factor $1/N_\phi$ follows from the area
$S=L_xL_y=2\pi\lb^2N_\phi$ and the normalization of
$U$ in Eq.~\eqref{eq:thickness}. This direct matrix element applies
to active and virtual legs; the uniform $\bm q=0$ mode is treated
in Sec.~\ref{sec:charge}.

In the Landau gauge, choose the guiding-center coordinate
$X_k=\lb^2q_0k$, with $q_0=2\pi/L_y$. The single-particle factor is
\begin{equation}
 \mathcal M_{41}(\bm q)
 =\delta'_{k_4,k_1+q_y/q_0}
 e^{i q_x\lb^2(q_0k_1+q_y/2)}
 F_{n_4n_1}(\bm q).
 \label{eq:torus-formfactors}
\end{equation}
The primed delta imposes equality modulo $N_\phi$ accourding to the 
periodic boundary condition, and
$\mathcal M_{32}(-\bm q)$ follows from the same definition.
With $\bm\eta$ the cyclotron coordinate, the form factor
$F_{nn'}(\bm q)=\langle n|e^{i\bm q\cdot\bm\eta}|n'\rangle$ is
\begin{equation*}
\begin{aligned}
 F_{nn'}(\bm q)={}&
 \sqrt{\frac{\min(n,n')!}{\max(n,n')!}}\,e^{-q^2\lb^2/4}
 L_{\min(n,n')}^{|n-n'|}\!\left(\frac{q^2\lb^2}{2}\right)
 \\
 &\times\left[
 \frac{[\operatorname{sgn}(n'-n)q_y+i q_x]\lb}{\sqrt2}
 \right]^{|n-n'|},
\end{aligned}
\end{equation*}
where $L$ is an associated Laguerre polynomial.

\subsection{Component-resolved one-loop Hamiltonian}

We now give the explicit Hamiltonian for layer-conserving Coulomb
vertices in a localized component basis. The active electrons have
physical spin $+$; their component index remains dynamical. Write
$c_{j\alpha}=c_{j\alpha,+}$, where $j$ labels an active guiding-center
orbital and $\alpha$ labels its component. The direct screened matrix
element $V_{43;21}^{\alpha\beta}$ connects $1\alpha,2\beta$ to
$4\alpha,3\beta$. It includes the finite-width and orbital form factors
and is distinct from the antisymmetrized vertex
\begin{equation}
 \vtx_{43;21}^{\alpha'\beta';\beta\alpha}
 =V_{43;21}^{\alpha\beta}\delta_{\alpha'\alpha}\delta_{\beta'\beta}
 -V_{34;21}^{\alpha\beta}\delta_{\alpha'\beta}\delta_{\beta'\alpha}.
 \label{eq:antisym-vertex}
\end{equation}

The screened interaction and its one-loop corrections then take the form
\begin{align}
 H_{\mathrm{eff}}={}&H_1+H_{\mathrm{cap}}
 +\sum_{1\ldots 4}\sum_{\alpha\beta}
 K_{43;21}^{\alpha\beta}
 c_{4\alpha}^\dagger c_{3\beta}^\dagger c_{2\beta}c_{1\alpha}\notag\\
 &+\sum_{1\ldots 4}\sum_{\alpha\beta\alpha'\beta'}
 N_{43;21}^{\alpha'\beta';\beta\alpha}
 c_{4\alpha'}^\dagger c_{3\beta'}^\dagger c_{2\beta}c_{1\alpha}\notag\\
 &+\sum_{1\ldots 6}\sum_{\alpha\beta\gamma}
 W_{654;321}^{\alpha\beta\gamma}
 c_{6\alpha}^\dagger c_{5\beta}^\dagger c_{4\gamma}^\dagger c_{3\gamma}c_{2\beta}c_{1\alpha}.
 \label{eq:heff}
\end{align}
All external orbital sums run over the active space (set $\Aset$).
Orbital and component indices are summed over all ordered tuples.
The explicit Hamiltonian is given in
Appendix~\ref{app:full-hamiltonian}. The coefficients $K,N,W$ include the combinatorial factors for
the displayed operator strings. 
Component-independent one-body
shifts contribute only an overall energy at fixed $N_e$ in the
balanced, layer-symmetric calculations.

The first two-body coefficient is
\begin{equation}
 K_{43;21}^{\alpha\beta}
 =\frac12 V_{43;21}^{\alpha\beta}
 +B_{43;21}^{\alpha\beta}+Z_{43;21}^{\alpha\beta}.
 \label{eq:K-coefficient}
\end{equation}
Here $B$ and $Z$ are the particle--particle and particle--hole
corrections, respectively. We evaluate the standard one-loop
contractions of Ref.~\cite{Peterson2013} with screened vertices,
retaining the component labels and restricting residual virtual
states to $\Cset$.

Let $\xi_{x\lambda s}=E_{x\lambda s}-E_{\mathrm{ref}}$ denote the signed
virtual-level energy in the reference used to construct the vertices.
For the balanced, degenerate active-level reference it is measured
from the common active energy. The label $x$ includes the guiding
center and any virtual subband and orbital indices. A prime restricts
the virtual state to $\Cset$, with the layer and spin on each line
included in that restriction. The three-body coefficient is
\begin{equation}
 W_{654;321}^{\alpha\beta\gamma}
 =-\frac12\sum_x'\left[
 \frac{V_{6x;21}^{\alpha\beta}V_{45;x3}^{\gamma\beta}}{\xi_{x\beta+}}
 +\frac{V_{x5;21}^{\alpha\beta}V_{46;x3}^{\gamma\alpha}}{\xi_{x\alpha+}}
 \right].
 \label{eq:W-coefficient}
\end{equation}
The two paths sample the virtual spectra of layers $\beta$ and
$\alpha$, respectively.
The coefficient follows from contracting one virtual line in the second
order cumulant of the antisymmetrized interaction.
With $\theta(x)$ the Heaviside step function, normal ordering
produces the two-body tensor
\begin{align}
 N_{43;21}^{\alpha'\beta';\beta\alpha}
 ={}&\sum_{x\lambda}'\sum_{x_0\lambda'}^{\Aset}\Biggl[
 -\frac{\theta(-\xi_{x\lambda+})}{\xi_{x\lambda+}}
 \vtx_{x3;x_01}^{\lambda\beta';\lambda'\alpha}
 \vtx_{4x_0;2x}^{\alpha'\lambda';\beta\lambda}
 \notag\\
 &
 +\frac14\frac{\theta(\xi_{x\lambda+})}{\xi_{x\lambda+}}
 \vtx_{xx_0;21}^{\lambda\lambda';\beta\alpha}
 \vtx_{43;xx_0}^{\alpha'\beta';\lambda\lambda'}\Biggr].
 \label{eq:N-coefficient}
\end{align}
The contracted
state $x_0\lambda'$ belongs to $\Aset$, whereas
$x\lambda$ belongs to $\Cset$. The tensor has nonzero entries only
for the direct or
exchanged assignments
$(\alpha',\beta')=(\alpha,\beta)$ or $(\beta,\alpha)$.
Retaining both assignments until the operator contractions are complete
avoids losing component exchange terms. In particular, $N$ cannot be
replaced by a scalar correction before this step.

The component sums in Eqs.~\eqref{eq:heff}--\eqref{eq:N-coefficient}
extend to more than two localized components under the same
layer-conserving vertex assumption. For one active component, the operator structure is that of the
single-component screening and perturbation approach of
Ref.~\cite{Luo2024}.

The full treatment combines restricted RPA screening and residual
one-loop corrections. Finite thickness softens the short-range
Coulomb interaction~\cite{Peterson2013}; together with larger virtual
excitation energies, this is expected to suppress higher-order
corrections from remote Landau levels. Both screening and perturbation
remain approximate and omit some many-body correlations.

\subsection{Tunneling, bias, and the uniform charge mode}\label{sec:charge}

For a bilayer, $\Delta_b$ is the layer bias and
$n_{j\alpha}=c_{j\alpha}^\dagger c_{j\alpha}$ is the occupation
operator. Our tunneling convention is
\begin{align}
 H_1&=\sum_j\left[t(c_{jL}^\dagger c_{jR}+
 c_{jR}^\dagger c_{jL})
 +\frac{\Delta_b}{2}(n_{jL}-n_{jR})\right],\notag\\
 \eta&=\frac{\Delta_{\mathrm{SAS}}}{\EC}
 =\frac{2|t|}{\EC}\qquad(\Delta_b=0).
 \label{eq:tunneling}
\end{align}
Thus positive $t$ selects the lower spinor
$\chi_-=(L-R)/\sqrt 2$. The names symmetric and antisymmetric depend
on the phase convention for the localized basis; the energy ordering
and embedded trial state must agree.

Charge neutrality removes the divergent uniform total-charge mode,
but a relative-layer capacitive energy remains. Let
$N_\alpha=\sum_j n_{j\alpha}$ and $S_z=(N_L-N_R)/2$. For a fixed
balanced background,
\begin{align}
 H_{\mathrm{cap}}&=\frac{\EC}{N_\phi}
 \frac{d_{\mathrm{eff}}}{\lb}S_z^2,\notag\\
 d_{\mathrm{eff}}&=D-W\left(\frac13-\frac{5}{4\pi^2}\right).
 \label{eq:capacitance}
\end{align}
The second line applies to two disjoint wells of equal width $W$
with ground-subband occupations and center separation $D$. It follows
from the small-$q$ limits of the transverse form factors and includes
the finite-width correction to the energy cost of layer imbalance.
The background remains fixed while tunneling redistributes electrons.
We use this fixed-profile charging term and neglect the feedback of
virtual subband polarization on the uniform capacitance.

\section{Exact diagonalization and phase diagnostics}\label{sec:diagnostics}

\subsection{Numerical setup}

We use the reference energies and occupations of
Eq.~\eqref{eq:reference-energy} and the material parameters and
virtual-level windows in Table~\ref{tab:settings}. The GaAs spectra
retain ten low-energy eigenvalues per independent momentum sector.
We reconstruct the remaining sectors using $D_4$ symmetry on square
tori and $D_2$ symmetry on rectangular tori. Appendix~\ref{app:numerics}
summarizes the interaction settings.

\subsection{Torus spectra and competing manifolds}

We use the many-particle translation symmetry of the
torus~\cite{Haldane1985}, which permits a comparison of candidate
paired states in the same geometry~\cite{RezayiHaldane2000}.
Here $N_e$ counts active electrons, and we set
$\nu_{\mathrm{active}}=N_e/N_\phi=1/2$, so $N_\phi=2N_e$.
The total filling is $\nu=\nu_{\mathrm{filled}}+\nu_{\mathrm{active}}$,
where $\nu_{\mathrm{filled}}$ counts the frozen filled levels.
For LR00, $\nu_{\mathrm{filled}}=0$ and $\nu=1/2$. We retain all allowed component populations when tunneling
is present.
After fixing the ordinary center-of-mass degeneracy, the candidate Pf
and 331 manifolds contain three and four quasi-degenerate relative-momentum states,
respectively. In the relative-momentum convention used here, the
Pf sectors are $(0,N_e/2)$, $(N_e/2,0)$, and $(N_e/2,N_e/2)$, while 
the 331 sectors also include $(0,0)$. 
The aspect ratio is $\lambda=L_x/L_y$, with
$L_xL_y=2\pi N_\phi\lb^2$.

Let $\mathcal M_{\Pf}$ contain the lowest ED state in each of the
three Pf target sectors. Sorting their energies as
$E_{\Pf,1}\leq E_{\Pf,2}\leq E_{\Pf,3}$, define
\begin{align}
 \delta_{\Pf}&=E_{\Pf,3}-E_{\Pf,1},\notag\\
 \Delta_{\Pf}&=\min_{\psi\notin\mathcal M_{\Pf}}E_\psi-E_{\Pf,3}.
 \label{eq:manifold-gaps}
\end{align}
The second quantity, $\Delta_{\Pf}$, can be negative when a state outside the target
triplet lies below its highest member. It equals the usual $E_4-E_3$ only when the triplet
is the lowest manifold. We call $\Delta_{\Pf}$ the manifold gap and compute it from all
retained eigenvalues, including excitations in the target sectors.
Plots of sector minima display the ordering of competing momenta
and do not themselves give this full-spectrum gap.
To show the low-energy excitation spectra, we also plot all ten retained
levels per independent sector against the momentum magnitude, as in
Refs.~\cite{Luo2022,Luo2024}. On a square torus, a sector with
relative-momentum indices $(K_x,K_y)$ has
$k\lb=\sqrt{2\pi/N_\phi}\sqrt{K_x^2+K_y^2}$ in the independent
momentum region. Energies are measured from the ground-state energy $E_0$ of
each calculation, in units of $\EC$. 

The square-torus calculations use symmetry reduction, with independent
rectangular-torus checks where available. Labels such as PF, 331, and
OTH summarize finite-size diagnostics. We refer to PF and 331 as
Pf-like and 331-like, respectively; OTH denotes points not assigned
to either candidate by the following rule.
A candidate passes the spectral test when the sectors of the lowest
three (Pf) or four (331) states match its target sectors, including
multiplicity. If only one candidate passes, it sets the label. If
both pass, we compare their mean overlaps over the respective
manifolds and choose the larger one, assigning a tie to 331. If neither
passes, the label is OTH. No overlap threshold enters this classification. Since sector
ordering alone does not test near degeneracy, we also examine
$\delta_{\Pf}$ and $\Delta_{\Pf}$. A change of label alone does not
establish a topological phase transition.

\subsection{Total wave-function overlaps}

The 331 trial state is defined directly in the two-component space.
The Pf trial is the torus Moore--Read state, and its APf partner is
obtained by particle--hole conjugation in the single-component trial
space~\cite{Levin2007,Lee2007}. This conjugation does not impose
Pf--APf degeneracy in the full bilayer space: at
$N_e=N_\phi/2$, only one quarter of its $2N_\phi$ active orbitals
is occupied. We embed either normalized state
into a layer spinor $\chi$ by replacing its creation operators with
$d_j^\dagger=u c_{jL}^\dagger+v c_{jR}^\dagger$, where
$|u|^2+|v|^2=1$. At the balanced, positive-$t$ points studied here,
we use the lower spinor $\chi_-=(L-R)/\sqrt2$ of
Eq.~\eqref{eq:tunneling}. Denoting each resulting trial by $\Phi_X$,
the total overlap with a normalized full ED state is
\begin{equation}
 A_X=|\langle\Phi_X|\Psi_{\mathrm{ED}}\rangle|,
 \qquad X=331,\Pf,\APf.
 \label{eq:overlap-definitions}
\end{equation}
The trials are
compared in the same Hilbert space with matched momentum and
center-of-mass conventions. Their finite-size nonorthogonality means
that a larger Pf overlap provides a relative wave-function preference;
we interpret it together with the spectral diagnostics.
We report $A_{\Pf}^{\min}$, the minimum over the three target sectors,
and $\overline A_{\Pf}$, their arithmetic mean. 

\section[Wide GaAs quantum wells]{Wide \protect\NoCaseChange{GaAs} quantum wells}\label{sec:gaas}

\subsection{Experimental context and effective two-component model}

Wide GaAs quantum wells provide an experimental setting in which to
examine the competition between two-component and paired states in the
lowest Landau level. Early observations established the half-filled
state in bilayer electron systems~\cite{Suen1992,Eisenstein1992}, and
later wide-well measurements mapped its dependence on density,
confinement, and tunneling~\cite{Shabani2013}.
Fixed-phase diffusion Monte Carlo calculations that include finite
width and LLM also support a one-component Pfaffian interpretation
in wide wells~\cite{Zhao2021}.
Singh \textit{et al.}~\cite{Singh2024} observed a
strengthening of the $\nu=1/2$ state together with an abrupt enhancement
of the neighboring $7/13$ and $8/17$ fractions upon increasing the
electron density. Within the Levin--Halperin hierarchy~\cite{Levin2009},
these fractions are the simplest daughters of a Pfaffian parent.
Recent numerical work further supports the relation between the
stability of paired parents and their daughters~\cite{Yutushui2025}.
This motivates testing whether the effective Hamiltonian supports a
Pfaffian-favored state at $\nu=1/2$. We calculate the parent state;
the experimentally inferred transition between Jain states~\cite{Jain1989}
and daughter states at neighboring fillings is not calculated directly.

We represent the bilayer-like transverse charge distribution by two
localized components in their lowest transverse subbands and lowest
orbital Landau levels. The parameters are $m^*=0.067m_e$,
$\epsilon_r=12.9$, zero layer bias, and zero tilt. We take the
reference density $n_e=1.33\times10^{11}\,\mathrm{cm}^{-2}$ from
the $72.5$-nm well of Singh \textit{et al.}, near the onset of the
enhanced $7/13$ state~\cite{Singh2024}. The reference magnetic field 
is taken at this density, the half-filled
parent occurs at $B=2hn_e/e=11.0009$ T.

We approximate the experimental bilayer-like charge profile by two
infinite square wells of full width $W$ and center separation $D$.
The ground-subband density has a full width at half maximum of $W/2$.
We set $W+D=72.5$ nm to match the sample width and examine
$(W,D)=(34,38.5)$ and $(26,46.5)$ nm. At the reference field these
give $D/\lb=4.98$ and $6.01$. The experiment uses a density-dependent
separation from a self-consistent calculation. We vary $W$ and $D$
to test the sensitivity to the transverse profile.

\subsection{Geometry, tunneling, and the paired window}

\begin{figure*}[t]
 \centering
 \includegraphics[width=\textwidth]{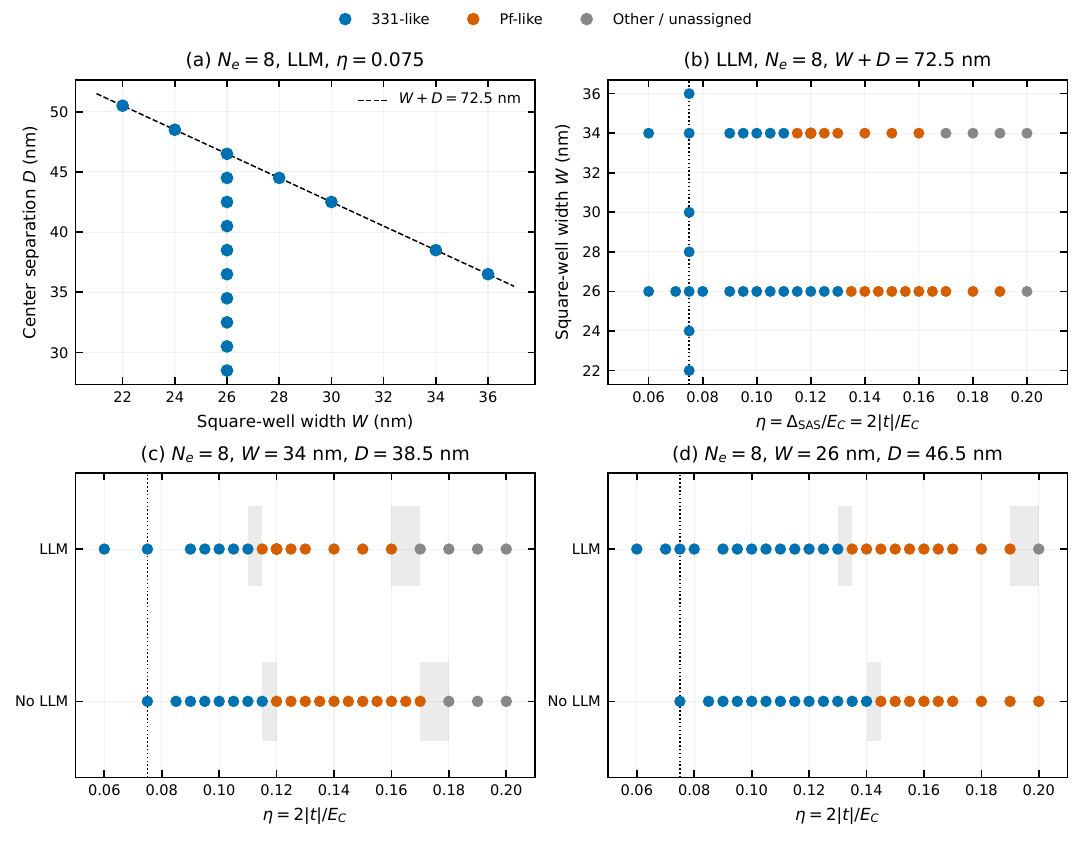}
 \caption{GaAs parameter maps at $\nu=1/2$ for $N_e=8$.
 $W$ is the full square-well width of each component, whose
 ground-subband density has FWHM $W/2$; $D$ is the center separation.
 (a) Geometry scan at $\eta=0.075$ with LLM.
 (b) Calculated points along $W+D=72.5$ nm with LLM.
 (c,d) Tunneling scans without and with LLM for the indicated
 geometries. LLM is evaluated using screening and perturbation.
 Colors show finite-size spectral-and-overlap classifications;
 shaded intervals bracket their sampled changes. Uncomputed regions
 are left blank. The dotted line marks $\eta=0.075$.}
 \label{fig:gaas-phase-map}
\end{figure*}

Figure~\ref{fig:gaas-phase-map} shows the computed $N_e=8$ parameter
points. At $\eta=0.075$, the geometry scan in panel (a) retains a
331-like classification across the sampled widths and separations.
Increasing tunneling accesses a paired window for both representative
geometries along $W+D=72.5$ nm [panel (b)]. Its location depends
strongly on the component profile: at $\eta=0.12$, the
$(34,38.5)$-nm model is Pf-like, whereas the $(26,46.5)$-nm model
remains 331-like. The component profile therefore matters even when the total well
extent is held fixed.

Panels (c,d) compare the same tunneling scans with and without LLM.
The sampled crossover brackets are summarized in Table~\ref{tab:gaas}.
For $(W,D)=(34,38.5)$ nm, LLM shifts the lower boundary from
$0.115$--$0.120$ to $0.110$--$0.115$; for $(26,46.5)$ nm, it shifts
from $0.140$--$0.145$ to $0.130$--$0.135$. Thus LLM favors entry
into the paired window at smaller tunneling in both scans.
For $(34,38.5)$ nm, the upper crossover occurs at
$0.160$--$0.170$ with LLM and at $0.170$--$0.180$ without it.
For $(26,46.5)$ nm, the upper crossover occurs at $0.190$--$0.200$
with LLM, while the bare result remains Pf-like through $\eta=0.200$.
The sampled Pf-like window thus shifts toward smaller tunneling. The label OTH beyond the window
indicates that the finite-size diagnostics do not identify either
candidate; it does not specify a thermodynamic phase.

At $W=34$ nm, $D=38.5$ nm, and $\eta=0.12$, both $N_e=6$
and $N_e=8$ have a Pf-like classification.

\begin{table}[htbp]
\caption{Sampled GaAs crossover brackets in $\eta$ at $N_e=8$.
LLM is treated by screening and perturbation. The brackets delimit
changes of finite-size classification, not extrapolated critical
points. A dash indicates that the Pf-like classification persists
through the largest sampled value, $\eta=0.200$.}
\label{tab:gaas}
\begin{ruledtabular}
\begin{tabular}{cccc}
$(W,D)$ (nm)&Treatment&331--PF&PF--OTH\\
\hline
$(34,38.5)$&No LLM&0.115--0.120&0.170--0.180\\
$(34,38.5)$&LLM&0.110--0.115&0.160--0.170\\
$(26,46.5)$&No LLM&0.140--0.145&---\\
$(26,46.5)$&LLM&0.130--0.135&0.190--0.200
\end{tabular}
\end{ruledtabular}
\end{table}

\begin{figure*}[t]
 \centering
 \includegraphics[width=0.9\textwidth]{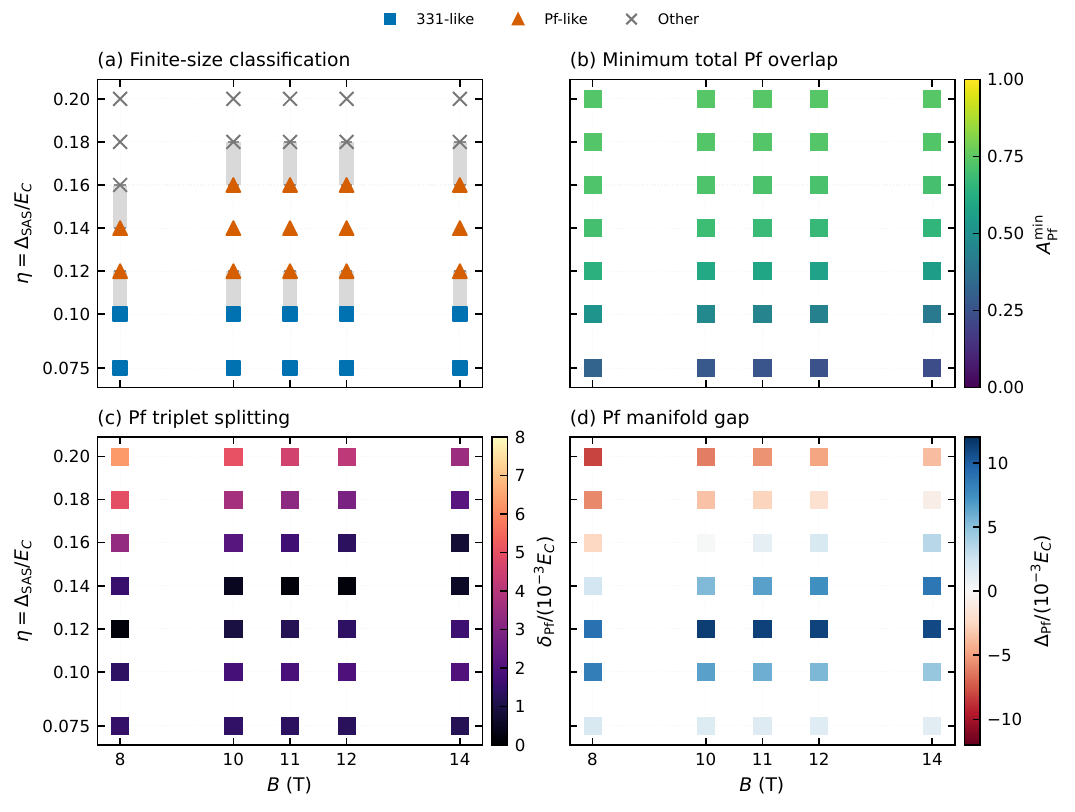}
 \caption{GaAs magnetic-field--tunneling map with LLM for $N_e=8$,
 $W=34$ nm, and $D=38.5$ nm. The 35 points sample
 $B=8,10,11.0009,12,14$ T and
 $\eta=0.075,0.10,0.12,0.14,0.16,0.18,0.20$.
 (a) Finite-size classification. Gray bars bracket changes between
 adjacent sampled values of $\eta$ at each field.
 (b) Minimum total Pf overlap over the target triplet.
 (c) Triplet splitting $\delta_{\Pf}$.
 (d) Manifold gap $\Delta_{\Pf}$, including all retained levels;
 negative values indicate an intruding state below the highest
 triplet member. Only computed points are colored; no interpolation
 between fields is used.}
 \label{fig:gaas-field-map}
\end{figure*}

Figure~\ref{fig:gaas-field-map} shows the full-LLM field scan at
fixed $(W,D)=(34,38.5)$ nm. All five fields have Pf-like
classifications at $\eta=0.12$ and $0.14$. At $\eta=0.16$, the
classification is Pf-like at the four sampled fields from $10$ to
$14$ T and OTH at $8$ T. At $10$ T, the positive manifold gap is $7.7\times10^{-5}\EC$, well below
the triplet splitting of $2.13\times10^{-3}\EC$. The lower crossover
is bracketed by $0.10$--$0.12$ throughout. The upper bracket is
$0.14$--$0.16$ at $8$ T and $0.16$--$0.18$ at the other four
fields, consistent with the finer $B\simeq11$ T scan in
Table~\ref{tab:gaas}.

At larger tunneling, the Pf overlap continues to increase even as
$\Delta_{\Pf}$ becomes negative. For example, at $B=14$ T the gap
changes from $3.32\times10^{-3}\EC$ at $\eta=0.16$ to
$-0.76\times10^{-3}\EC$ at $\eta=0.18$. Overlap alone therefore
does not identify an isolated Pf manifold. At fixed $\eta=0.12$,
$A_{\Pf}^{\min}$ decreases from $0.639$ at $8$ T to $0.553$ at
$14$ T, while the Pf-like classification is retained.

At $\eta=0.12$, the sampled bare-interaction points are Pf-like
for $B=8$--$12$ T, compared with $8$--$14$ T with LLM.
The $N_e=6$ LLM points are also Pf-like over $8$--$14$ T, but
their lower tunneling boundary, $0.080$--$0.085$ in both treatments,
shows appreciable size dependence. A fixed-$\eta$ scan varies the
physical tunneling with field and is distinct from the experimental
density trajectory.

\begin{figure*}[t]
 \centering
 \includegraphics[width=\textwidth]{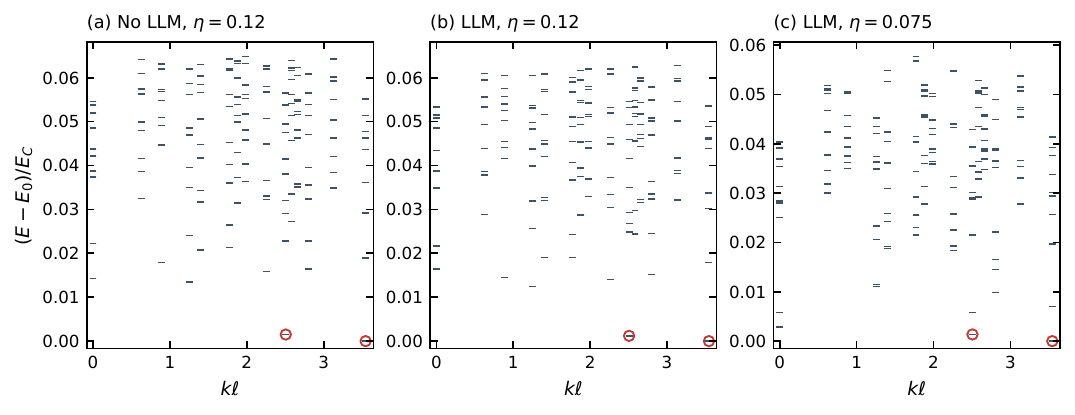}
 \caption{GaAs low-energy spectra at $N_e=8$, $B\simeq11$ T,
 $W=34$ nm, and $D=38.5$ nm on a square torus.
 (a,b) $\eta=0.12$, without and with LLM.
 (c) $\eta=0.075$ with LLM, in the 331-like region.
 Each panel shows ten levels per independent momentum sector;
 symmetry-related copies coincide. Red circles mark the lowest
 levels in the Pf target sectors. The $(0,4)$ and $(4,0)$ sectors
 share one circle, and $(4,4)$ gives the other.
 Energies are relative to each ground state. Panels (a,b) have the
 same energy scale.}
 \label{fig:momentum-spectra}
\end{figure*}

Figure~\ref{fig:momentum-spectra}(a,b) shows the GaAs low-energy
spectra at $\eta=0.12$. The Pf triplet remains separated from the
higher levels after including LLM. Its splitting decreases from
$1.502\times10^{-3}\EC$ to $1.206\times10^{-3}\EC$, while the
manifold gap changes from $0.012003\EC$ to $0.011233\EC$.
Thus LLM preserves the paired low-energy structure at this point,
with a smaller triplet splitting.

\subsection{Total overlaps with Pfaffian and anti-Pfaffian states}

\begin{figure*}[t]
 \centering
 \includegraphics[width=\textwidth]{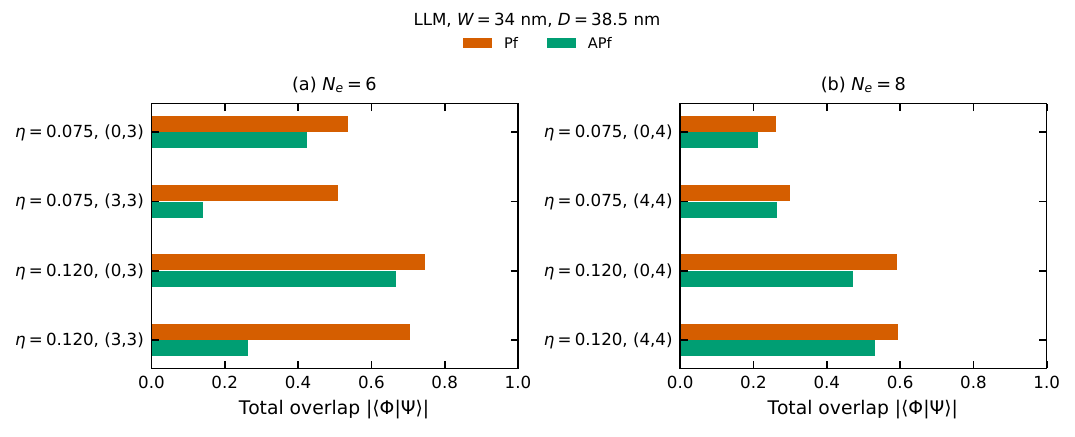}
 \caption{Total Pf and APf overlaps at $W=34$ nm and $D=38.5$ nm,
 with LLM evaluated by screening and perturbation.
 Panels (a,b) show $N_e=6,8$ at $\eta=0.075,0.120$ in the indicated
 momentum sectors. All values are unsquared inner-product magnitudes
 $A_X=|\langle\Phi_X|\Psi_{\mathrm{ED}}\rangle|$
 between normalized trial and full ED states.}
 \label{fig:gaas-overlaps}
\end{figure*}

We test the wave-function content of the paired region using the total
overlaps defined in Eq.~\eqref{eq:overlap-definitions}.
Figure~\ref{fig:gaas-overlaps} compares Pf and APf states at
$(W,D)=(34,38.5)$ nm for $N_e=6,8$. The independent momentum sectors
are $(0,N_e/2)$ and $(N_e/2,N_e/2)$; the sector $(N_e/2,0)$ is
related to the first by square-torus symmetry. At $\eta=0.12$,
where the spectra support a paired manifold, both independent sectors
favor Pf over APf. For $N_e=8$, the Pf and APf overlaps are
$(0.5902,0.4712)$ in sector $(0,4)$ and
$(0.5937,0.5316)$ in sector $(4,4)$.
Across ten representative parameter points, all 20 independent
sectors favor Pf; Appendix~\ref{app:numerics} summarizes this comparison.

Without LLM at the same $N_e=8$ point, the total $(\Pf,\APf)$
overlaps are $(0.5598,0.4463)$ in sector $(0,4)$ and
$(0.5643,0.5049)$ in sector $(4,4)$. Thus Pf already has a larger
overlap than APf in both sectors. Including LLM raises the Pf
overlaps to $0.5902$ and $0.5937$, respectively, while retaining
this ordering and the paired classification. The APf overlaps also
increase. The Pf--APf overlap difference grows slightly in both
sectors. These changes result from the combined LLM correction,
which includes the induced three-body interaction.
The mean total Pf overlap increases from about $0.561$ to $0.591$.
After projecting onto the lower tunneling spinor and renormalizing,
the mean Pf overlap changes only from about $0.945$ to $0.946$.
The increase in total overlap therefore mainly reflects greater
weight in the lower-spinor subspace.

At $\eta=0.075$, the finite-size classification remains 331-like,
while Pf retains the larger total overlap than APf.
Figure~\ref{fig:momentum-spectra}(c) shows the corresponding
$N_e=8$ spectrum with LLM. In addition to the Pf target sectors,
a low-lying $(0,0)$ state completes the four-sector 331 candidate
manifold. The Pf-overlap preference
therefore persists on both sides of the sampled 331--PF crossover.

\subsection{Comparison with experiment}

In the $72.5$-nm experimental well, the $8/17$ and $7/13$
fractions strengthen near $n_e=1.29\times10^{11}\,\mathrm{cm}^{-2}$
and $1.33\times10^{11}\,\mathrm{cm}^{-2}$, respectively. These densities
correspond to parent fields of $10.67$ and $11.00$ T. The reported
tunneling ratio near $0.075$ uses the Coulomb energy at each daughter
filling~\cite{Singh2024}. At fixed density the conversion to the
parent scale multiplies this ratio by $\sqrt{(1/2)/\nu_{\rm d}}$,
where $\nu_{\rm d}$ is the daughter filling. This gives
$\eta\simeq0.077$ for $8/17$ and $0.072$ for $7/13$. The scan at
$\eta=0.075$ probes that tunneling scale and is 331-like
for the geometries sampled in Fig.~\ref{fig:gaas-phase-map}(a).

At $B=11.0009$ T, the model with $(W,D)=(34,38.5)$ nm has a Pf-like
manifold at $\eta=0.12$. Its Pf overlap exceeds its APf overlap, consistent
with the Pfaffian-parent interpretation of the two observed daughter
fractions. LLM moves the lower edge of the sampled Pf-like window
closer to the experimental tunneling scale in both model geometries.
A quantitative comparison of the crossovers would require the
density-dependent charge profile and tunneling, as well as a
calculation at the daughter fillings.

The quantitative discrepancy between our results and the 
experimental tunneling scale may arise from finite-size 
effects and differences in the transverse Coulomb form 
factors associated with the simplified infinite-square-well 
approximation. Recent calculations using self-consistent subband wave functions further highlight the importance of realistic transverse charge profiles and electrostatic effects \cite{DasSarma2026}.

\section[LLM-assisted Pfaffian pairing in ZnO double wells]{LLM-assisted Pfaffian pairing in \protect\NoCaseChange{ZnO} double wells}\label{sec:zno}

\subsection{Model and parameter regime}

Earlier single-component ZnO studies established the importance of
screening and transverse confinement for strongly mixed quantum Hall
states~\cite{Luo2016ZnO,Luo2016Tilt,Luo2017,Luo2021,Luo2022}.
Experiments in MgZnO/ZnO have established fractional quantum Hall
states~\cite{Tsukazaki2010} and field-driven transitions involving
orbital mixing~\cite{Falson2015,Falson2018,FalsonReview2018}.
We now consider a prospective double-well ZnO system at total filling
$\nu=1/2$. We first study LR00, with $(n_L,n_R)=(0,0)$. We use an electron effective
mass $m^*=0.30m_e$ and a dielectric constant
$\epsilon_r=8.50$. Each component occupies the ground subband of an
infinite square well of full width $W=7.5$ nm with half width of the 
wave function being $5$ nm; $D$ denotes the
center-to-center well separation. The calculations have zero bias,
zero tilt, and square torus geometry. The virtual-level windows are specified by
Eq.~\eqref{eq:partition} and Table~\ref{tab:settings}. The representative value $t/\EC\simeq0.06$ corresponds to
$\eta\simeq0.12$.

In the available ZnO comparisons, screening gives results close to
those of the full treatment.
In the ZnO LR00 figures, ``LLM'' denotes the interaction including
Landau-level mixing, and ``No LLM'' denotes the bare projected
interaction. The effective interaction and numerical settings are
specified in Appendix~\ref{app:numerics}.

\subsection{Modification of the paired regime}

\begin{figure*}[tbp]
\includegraphics[width=0.9\textwidth]{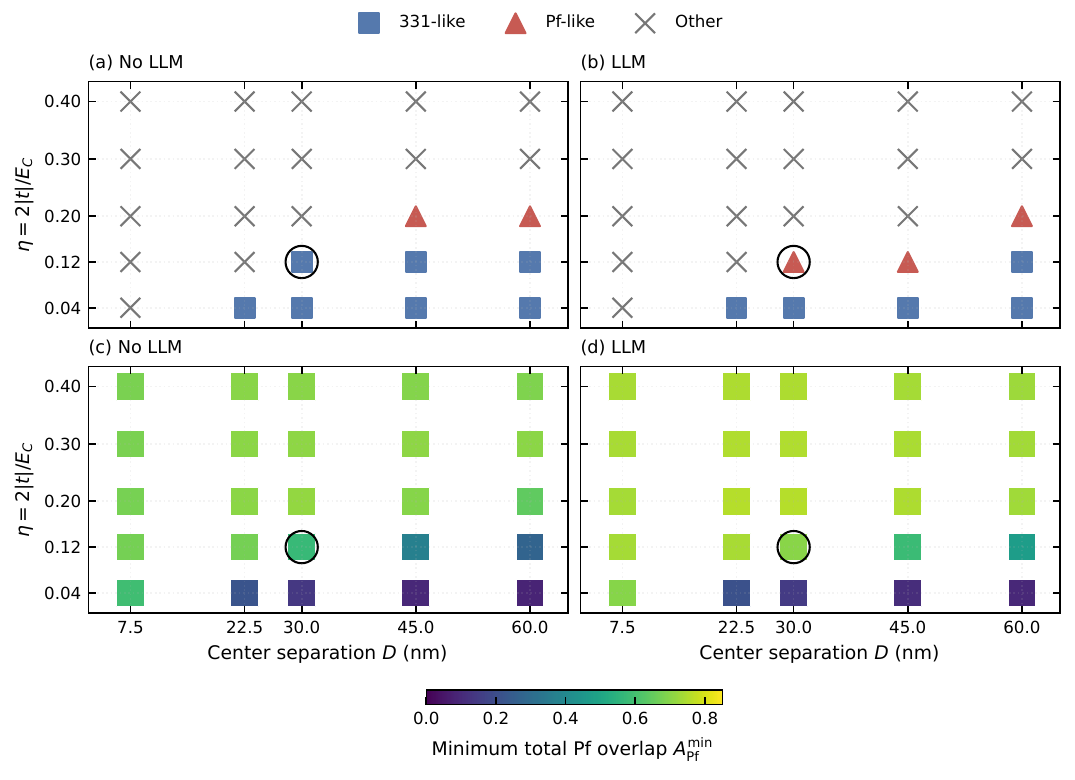}
\caption{ZnO LR00 at $N_e=8$, $B=9$ T, and $W=7.5$ nm.
(a,b) Finite-size classifications for 25 matched points in the
$(D,\eta)$ plane; shapes distinguish the three labels. (c,d) Minimum
total Pf overlap among the three target sectors. Left, No LLM; right,
LLM. Black circles mark the representative point of Fig.~\ref{fig:zno-anchor}. Only computed
points are shown.}
\label{fig:zno-map}
\end{figure*}

Figure~\ref{fig:zno-map} compares 25 matched LR00 points at $B=9$ T
and $N_e=8$. LLM increases the minimum total Pf overlap at 24 of the
25 points. At $\eta\simeq0.12$, the points at $D=30$ and $45$ nm
both change from 331-like to Pf-like, with the minimum overlap rising
from $0.573$ to $0.700$ and from $0.367$ to $0.580$, respectively.
At $D=45$ nm and $\eta\simeq0.20$, the overlap also grows, but the
spectrum loses its Pf-like classification. The number of Pf-like points
therefore rises from two to three, with the gains at lower tunneling.

These results suggest that LLM can modify the competition between two-component 331 correlations and Pfaffian pairing, rather than simply suppressing fractional quantum Hall correlations. The emergence of Pf-like states at weaker tunneling indicates that the renormalized interactions can favor pairing without increasing the bare tunneling strength. In a multicomponent system, LLM modifies both intra- and intercomponent interactions, potentially shifting their balance in favor of the paired state. 

\subsection{Total overlaps and finite-size evidence}

\begin{figure*}[t]
 \centering
 \includegraphics[width=0.9\textwidth]{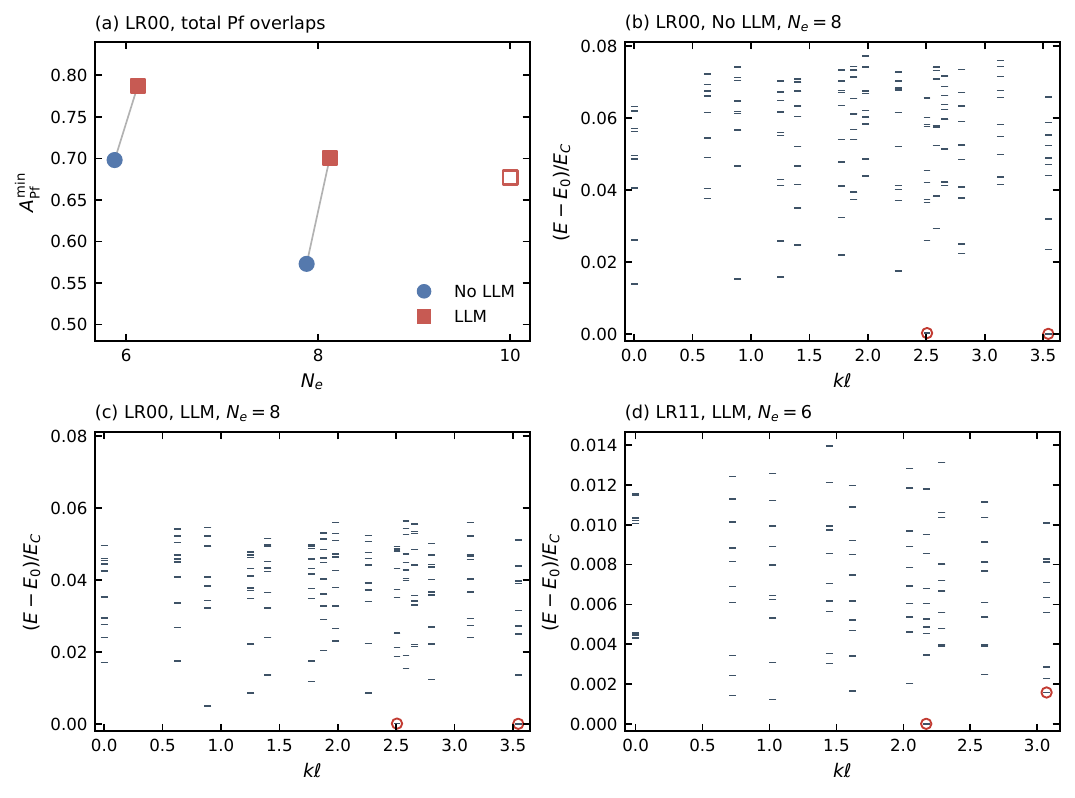}
 \caption{ZnO results at $B=9$ T, $W=7.5$ nm, $D=30$ nm,
 and $t=1.19$ meV. (a) Minimum total Pf overlaps for LR00;
 the open ten-electron symbol has no matched bare counterpart.
 (b,c) LR00 low-energy spectra at $N_e=8$, without and with LLM.
 (d) LR11, $(n_L,n_R)=(1,1)$, at $N_e=6$ and active filling
 $1/2$, evaluated with the full LLM treatment.
 The square-torus spectra show ten levels per independent sector,
 with the conventions of Fig.~\ref{fig:momentum-spectra}.
 Red circles mark the lowest levels in the Pf target sectors.
 Panels (b,c) use the same energy scale. In (d), a state outside
 the target triplet lies below its highest member.}
 \label{fig:zno-anchor}
 \label{fig:zno-spectra}
\end{figure*}

Figure~\ref{fig:zno-anchor}(a) shows $A_{\Pf}^{\min}$ at
$B=9$ T, $D=30$ nm, and $t=1.19$ meV. For $N_e=6$, it rises from $0.698$ to $0.787$.
Figures~\ref{fig:zno-spectra}(b,c) show the $N_e=8$ spectra.
In the bare spectrum, the three Pf target sectors are already lowest.
The fourth state lies in $(0,0)$, so both candidates pass the spectral
test and the larger 331 overlap determines the label. With LLM the
fourth state moves to $(1,1)$, leaving Pf as the sole candidate under
the spectral test. The triplet splitting falls from
$2.04\times10^{-4}\EC$ to $6.50\times10^{-5}\EC$.
The corresponding manifold gap decreases from
$1.362\times10^{-2}\EC$ to $4.824\times10^{-3}\EC$.
Mixing thus strengthens the Pf correlations and brings the three
target levels closer together while reducing their separation from
higher states.

For $N_e=10$, the same physical point retains the Pf sector ordering,
with minimum total overlap $0.677$, splitting
$3.35\times10^{-3}\EC$, and manifold gap
$4.70\times10^{-4}\EC$. The splitting exceeds the manifold gap,
so this larger system does not show the nearly degenerate triplet
seen at $N_e=8$. It supplies a further size check on the sector
ordering, without establishing convergence of the paired manifold.

Although LLM enhances Pfaffian correlations and reduces the triplet splitting, it also decreases the manifold gap. The ten-electron result further reveals appreciable finite-size effects. Thus, enhanced Pfaffian correlations do not necessarily imply a more robust incompressible phase.

\subsection{Dependence on the active Landau level}

Table~\ref{tab:lr11} gives two full-treatment checks with both active
levels in the first excited orbital Landau level,
$(n_L,n_R)=(1,1)$ (LR11). Here
$\nu_{\mathrm{active}}=1/2$; the reference additionally fills both
$n=0$ spin branches in each layer, contributing
$\nu_{\mathrm{filled}}=4$, so the total filling is $\nu=9/2$.
The LR00 and LR11 models therefore
differ in both the active orbital and the filled-level background.
At the LR00 representative geometry and field, one of the lowest
three LR11 states lies outside the Pf target sectors, as shown in
Fig.~\ref{fig:zno-spectra}(d). The Pf manifold gap is then
negative, $\Delta_{\Pf}=-3.63\times10^{-4}\EC$.
The other LR11 point is classified as Pf-like, so these examples
do not exclude pairing in LR11.

\begin{table}[tbp]
\caption{ZnO LR11 examples at $N_e=6$, $W=7.5$ nm, evaluated by screening and perturbation.
The active filling is $\nu_{\mathrm{active}}=1/2$ and the total
filling is $\nu=9/2$. The last two columns are in units of $10^{-3}\EC$.}
\label{tab:lr11}
\begin{ruledtabular}
\begin{tabular}{ccccccc}
$B$ (T)&$D$ (nm)&$t$ (meV)&Label&$A_{\Pf}^{\min}$&$\delta_{\Pf}$&$\Delta_{\Pf}$\\
\hline
9&30&1.19&OTH&0.000&1.575&$-0.363$\\
15&45&0.51&PF&0.478&0.382&0.942
\end{tabular}
\end{ruledtabular}
\end{table}

The LR11 examples are less favorable than the LR00 representative
point. Because both the active orbital and the filled-level background
change, this comparison does not isolate their separate effects.

\section{Discussion and conclusions}\label{sec:discussion}
\label{sec:conclusion}

We have extended the screening and perturbation treatment of LLM
to multiple localized components. Tensor screening retains the
subband transition channels, while the one-loop Hamiltonian includes
the component-resolved two- and three-body corrections.

In the wide-well GaAs model, LLM shifts the sampled Pf-like
window toward smaller tunneling. The magnetic-field scan finds
Pf-like classifications at $\eta=0.12$ and $0.14$ at all five
fields from $8$ to $14$ T. At a representative paired point, the
full correction increases the total Pf overlap and retains
$A_{\Pf}>A_{\APf}$. These finite-size results are consistent
with the experimental Pfaffian-parent interpretation. A quantitative
comparison will require more realistic transverse profiles, larger
systems, and the experimental density-dependent tunneling trajectory.

In prospective ZnO double wells, LLM strengthens Pf correlations
across nearly the entire matched LR00 slice and produces two new
Pf-like points at weaker tunneling. At the eight-electron
representative point it reduces both the triplet splitting and the
gap to higher states. The LR11 examples illustrate the sensitivity
to the choice of active orbital and filled-level background.

Our results also motivate experimental investigations of engineered ZnO double quantum wells, where interlayer tunneling and layer separation could provide control over the competition between 331 and Pfaffian correlations. In particular, measurements of the activation gap and its dependence on tunneling may help test the predicted LLM-assisted pairing regime.

The calculations identify where mixing favors Pf correlations in
these finite systems. Size scaling and independent topological
diagnostics, such as the entanglement spectrum~\cite{LiHaldane2008},
would help determine the thermodynamic phases.

\begin{acknowledgments}
We thank Hao Wang for helpful suggestions and discussions. This work
was supported by the Natural Science Foundation of Hunan Province 
(Grant No. 2025JJ50019). We are grateful to the High Performance
Computing Center of Central South University for partial
support of this work.
\end{acknowledgments}


\appendix
\section{Complete effective Hamiltonian}\label{app:vertices}
\label{app:full-hamiltonian}

The loop terms in Eq.~\eqref{eq:heff} use zero external frequency
and a localized reference with $t=\Delta_b=0$ and common active
spin $\sigma=+$ in both layers. The active levels are degenerate.
All external states and the contracted state $x_0\lambda'$ are in
$\Aset$ and carry spin $\sigma$. Primed sums run over $\Cset$ with
the indicated layer and spin labels. The closed particle--hole bubble
sums over both spins. Terms with zero occupation numerator are omitted.
Normal ordering uses the antisymmetrized vertex in
Eq.~\eqref{eq:antisym-vertex}.
The full one-loop effective Hamiltonian explicitly reads
\begin{widetext}
\begin{equation}
\begin{aligned}
H_{\mathrm{eff}}={}&
\sum_j^{\Aset}\bigg[
 t\left(c_{jL}^\dagger c_{jR}+c_{jR}^\dagger c_{jL}\right)
 +\frac{\Delta_b}{2}
 \left(c_{jL}^\dagger c_{jL}-c_{jR}^\dagger c_{jR}\right)
\bigg]
 +\frac{\EC\,d_{\mathrm{eff}}}{N_\phi\lb}S_z^2
+\frac12\sum_{1\ldots 4}^{\Aset}\sum_{\alpha\beta}
 V_{43;21}^{\alpha\beta}
 c_{4\alpha}^\dagger c_{3\beta}^\dagger c_{2\beta}c_{1\alpha}
\\[4pt]
&+\frac14\sum_{1\ldots 4}^{\Aset}\sum_{\alpha\beta}
 \sum_{xx'}'\bigg[
 V_{xx';21}^{\alpha\beta}V_{43;x'x}^{\alpha\beta}
 \frac{\theta(\xi_{x\alpha\sigma})-\theta(-\xi_{x'\beta\sigma})}
 {-\xi_{x'\beta\sigma}-\xi_{x\alpha\sigma}}
 +V_{x'x;21}^{\alpha\beta}V_{43;xx'}^{\alpha\beta}
 \frac{\theta(\xi_{x\beta\sigma})-\theta(-\xi_{x'\alpha\sigma})}
 {-\xi_{x'\alpha\sigma}-\xi_{x\beta\sigma}}
 \bigg]
 c_{4\alpha}^\dagger c_{3\beta}^\dagger c_{2\beta}c_{1\alpha}
\\[4pt]
&-\frac12\sum_{1\ldots 4}^{\Aset}\sum_{\alpha\beta}
 \sum_{xx'\lambda\lambda's}'\bigg[
 V_{x3;x'1}^{\alpha\beta}V_{4x';2x}^{\alpha\beta}
 \delta_{\lambda\alpha}\delta_{\lambda'\beta}\delta_{s\sigma}
 +\delta_{\lambda'\lambda}\delta_{s\sigma}
 \left(
 V_{x4;x'1}^{\alpha\alpha}V_{x'3;2x}^{\alpha\beta}
 \delta_{\lambda\alpha}
 +V_{4x;x'1}^{\alpha\beta}V_{3x';2x}^{\beta\beta}
 \delta_{\lambda\beta}
 \right)
\\[-2pt]
&\hspace{32mm}
 -\delta_{\lambda'\lambda}
 V_{4x;x'1}^{\alpha\lambda}V_{x'3;2x}^{\lambda\beta}
 \bigg]
 \frac{\theta(\xi_{x\lambda s})-\theta(\xi_{x'\lambda's})}
 {\xi_{x'\lambda's}-\xi_{x\lambda s}}
 c_{4\alpha}^\dagger c_{3\beta}^\dagger c_{2\beta}c_{1\alpha}
\\[4pt]
&+\sum_{1\ldots 4}^{\Aset}\sum_{\alpha\beta\alpha'\beta'}
 \sum_{x\lambda}'\sum_{x_0\lambda'}^{\Aset}
 \left[
 -\frac{\theta(-\xi_{x\lambda\sigma})}{\xi_{x\lambda\sigma}}
 \vtx_{x3;x_01}^{\lambda\beta';\lambda'\alpha}
 \vtx_{4x_0;2x}^{\alpha'\lambda';\beta\lambda}
 +\frac{\theta(\xi_{x\lambda\sigma})}{4\xi_{x\lambda\sigma}}
 \vtx_{xx_0;21}^{\lambda\lambda';\beta\alpha}
 \vtx_{43;xx_0}^{\alpha'\beta';\lambda\lambda'}
 \right]
 c_{4\alpha'}^\dagger c_{3\beta'}^\dagger c_{2\beta}c_{1\alpha}
\\[4pt]
&-\frac12\sum_{1\ldots 6}^{\Aset}\sum_{\alpha\beta\gamma}\sum_x'
 \left[
 \frac{V_{6x;21}^{\alpha\beta}V_{45;x3}^{\gamma\beta}}
 {\xi_{x\beta\sigma}}
 +\frac{V_{x5;21}^{\alpha\beta}V_{46;x3}^{\gamma\alpha}}
 {\xi_{x\alpha\sigma}}
 \right]
 c_{6\alpha}^\dagger c_{5\beta}^\dagger c_{4\gamma}^\dagger
 c_{3\gamma}c_{2\beta}c_{1\alpha}.
\end{aligned}
\label{eq:full-hamiltonian}
\end{equation}
\end{widetext}

\section{Numerical settings and supplementary results}\label{app:numerics}

\begin{table}[!t]
\caption{GaAs points used in the Pf--APf overlap comparison at
$B=11.0009$ T, with LLM. Each parameter point is tested in the independent momentum
sectors $(0,N_e/2)$ and $(N_e/2,N_e/2)$.}
\label{tab:gaas-overlap-points}
\begin{ruledtabular}
\begin{tabular}{cccc}
$N_e$&$W$ (nm)&$D$ (nm)&$\eta$\\
\hline
6&26&30.5&0.075, 0.120\\
6&26&46.5&0.075\\
6&34&38.5&0.075, 0.120\\
8&26&30.5&0.075, 0.120\\
8&26&46.5&0.090\\
8&34&38.5&0.075, 0.120
\end{tabular}
\end{ruledtabular}
\end{table}

For GaAs, LLM combines the restricted set-$\Bset$ polarization with
the residual corrections of Eq.~\eqref{eq:heff}.
Table~\ref{tab:gaas-overlap-points} lists the ten points used in the
Pf--APf overlap comparison.

For ZnO LR00, the static screened interaction uses particle--hole
pairs with unequal reference occupations. The LR11 examples in
Table~\ref{tab:lr11} are from screening and perturbation calculations
with the earlier one-loop coefficients. The LR00 grid contains 240
points for each interaction at each of $N_e=6$ and $8$, with
$B=3,6,9,12,15$ T, $D=7.5,15,22.5,30,45,60$ nm, and nominal
$t/\EC=0.02,0.04,0.06,0.08,0.10,0.12,0.15,0.20$.
We compute $\eta$ from the input tunneling amplitudes rounded in meV.


\begin{thebibliography}{99}
\bibitem{Halperin1983}
B. I. Halperin, Theory of the quantized Hall conductance,
\href{https://doi.org/10.5169/seals-115362}{Helv. Phys. Acta \textbf{56}, 75 (1983)}.

\bibitem{MooreRead1991}
G. Moore and N. Read, Nonabelions in the fractional quantum Hall effect,
\href{https://doi.org/10.1016/0550-3213(91)90407-O}{Nucl. Phys. B \textbf{360}, 362 (1991)}.

\bibitem{ReadGreen2000}
N. Read and D. Green,
Paired states of fermions in two dimensions with breaking of parity and time-reversal symmetries and the fractional quantum Hall effect,
\href{https://doi.org/10.1103/PhysRevB.61.10267}{Phys. Rev. B \textbf{61}, 10267 (2000)}.

\bibitem{Nayak2008}
C. Nayak, S. H. Simon, A. Stern, M. Freedman, and S. Das Sarma,
Non-Abelian anyons and topological quantum computation,
\href{https://doi.org/10.1103/RevModPhys.80.1083}{Rev. Mod. Phys. \textbf{80}, 1083 (2008)}.

\bibitem{Suen1992}
Y. W. Suen, L. W. Engel, M. B. Santos, M. Shayegan, and D. C. Tsui,
Observation of a $\nu=1/2$ fractional quantum Hall state in a double-layer electron system,
\href{https://doi.org/10.1103/PhysRevLett.68.1379}{Phys. Rev. Lett. \textbf{68}, 1379 (1992)}.

\bibitem{Eisenstein1992}
J. P. Eisenstein, G. S. Boebinger, L. N. Pfeiffer, K. W. West, and S. He,
New fractional quantum Hall state in double-layer two-dimensional electron systems,
\href{https://doi.org/10.1103/PhysRevLett.68.1383}{Phys. Rev. Lett. \textbf{68}, 1383 (1992)}.

\bibitem{Peterson2010}
M. R. Peterson and S. Das Sarma,
Quantum Hall phase diagram of half-filled bilayers in the lowest and the second orbital Landau levels: Abelian versus non-Abelian incompressible fractional quantum Hall states,
\href{https://doi.org/10.1103/PhysRevB.81.165304}{Phys. Rev. B \textbf{81}, 165304 (2010)}.

\bibitem{PetersonPapic2010}
M. R. Peterson, Z. Papi\'c, and S. Das Sarma,
Fractional quantum Hall effects in bilayers in the presence of interlayer tunneling and charge imbalance,
\href{https://doi.org/10.1103/PhysRevB.82.235312}{Phys. Rev. B \textbf{82}, 235312 (2010)}.

\bibitem{Papic2010}
Z. Papi\'c, M. O. Goerbig, N. Regnault, and M. V. Milovanovi\'c,
Tunneling-driven breakdown of the 331 state and the emergent Pfaffian
and composite Fermi liquid phases,
\href{https://doi.org/10.1103/PhysRevB.82.075302}{Phys. Rev. B \textbf{82}, 075302 (2010)}.

\bibitem{Zhu2016}
W. Zhu, Z. Liu, F. D. M. Haldane, and D. N. Sheng,
Fractional quantum Hall bilayers at half filling: Tunneling-driven
non-Abelian phase,
\href{https://doi.org/10.1103/PhysRevB.94.245147}{Phys. Rev. B \textbf{94}, 245147 (2016)}.

\bibitem{Scarola2010}
V. W. Scarola, C. May, M. R. Peterson, and M. Troyer,
Subband engineering even-denominator quantum Hall states,
\href{https://doi.org/10.1103/PhysRevB.82.121304}{Phys. Rev. B \textbf{82}, 121304(R) (2010)}.

\bibitem{Bishara2009}
W. Bishara and C. Nayak, Effect of Landau level mixing on the effective
interaction between electrons in the fractional quantum Hall regime,
\href{https://doi.org/10.1103/PhysRevB.80.121302}{Phys. Rev. B \textbf{80}, 121302(R) (2009)}.

\bibitem{Peterson2013}
M. R. Peterson and C. Nayak, More realistic Hamiltonians for the
fractional quantum Hall regime in GaAs and graphene,
\href{https://doi.org/10.1103/PhysRevB.87.245129}{Phys. Rev. B \textbf{87}, 245129 (2013)};
\href{https://doi.org/10.1103/PhysRevB.92.159902}{erratum, Phys. Rev. B \textbf{92}, 159902(E) (2015)}.

\bibitem{Sodemann2013}
I. Sodemann and A. H. MacDonald,
Landau level mixing and the fractional quantum Hall effect,
\href{https://doi.org/10.1103/PhysRevB.87.245425}{Phys. Rev. B \textbf{87}, 245425 (2013)}.

\bibitem{Simon2013}
S. H. Simon and E. H. Rezayi,
Landau level mixing in the perturbative limit,
\href{https://doi.org/10.1103/PhysRevB.87.155426}{Phys. Rev. B \textbf{87}, 155426 (2013)}.

\bibitem{Wooten2013}
R. E. Wooten, J. H. Macek, and J. J. Quinn,
Including Landau level mixing in numerical studies of the quantum Hall effect,
\href{https://doi.org/10.1103/PhysRevB.88.155421}{Phys. Rev. B \textbf{88}, 155421 (2013)}.

\bibitem{Aleiner1995}
I. L. Aleiner and L. I. Glazman,
Two-dimensional electron liquid in a weak magnetic field,
\href{https://doi.org/10.1103/PhysRevB.52.11296}{Phys. Rev. B \textbf{52}, 11296 (1995)}.

\bibitem{RezayiSimon2011}
E. H. Rezayi and S. H. Simon,
Breaking of particle-hole symmetry by Landau level mixing in the $\nu=5/2$ quantized Hall state,
\href{https://doi.org/10.1103/PhysRevLett.106.116801}{Phys. Rev. Lett. \textbf{106}, 116801 (2011)}.

\bibitem{Pakrouski2015}
K. Pakrouski, M. R. Peterson, T. Jolicoeur, V. W. Scarola, C. Nayak, and M. Troyer,
Phase diagram of the $\nu=5/2$ fractional quantum Hall effect: Effects of Landau-level mixing and nonzero width,
\href{https://doi.org/10.1103/PhysRevX.5.021004}{Phys. Rev. X \textbf{5}, 021004 (2015)};
\href{https://doi.org/10.1103/PhysRevX.5.029901}{erratum, Phys. Rev. X \textbf{5}, 029901 (2015)}.

\bibitem{Rezayi2017}
E. H. Rezayi,
Landau level mixing and the ground state of the $\nu=5/2$ quantum Hall effect,
\href{https://doi.org/10.1103/PhysRevLett.119.026801}{Phys. Rev. Lett. \textbf{119}, 026801 (2017)}.

\bibitem{Herviou2023}
L. Herviou and F. Mila,
Possible restoration of particle-hole symmetry in the 5/2-quantized Hall state at small magnetic field,
\href{https://doi.org/10.1103/PhysRevB.107.115137}{Phys. Rev. B \textbf{107}, 115137 (2023)}.

\bibitem{Luo2016ZnO}
W. Luo and T. Chakraborty, Missing fractional quantum Hall states in ZnO,
\href{https://doi.org/10.1103/PhysRevB.93.161103}{Phys. Rev. B \textbf{93}, 161103(R) (2016)};
preprint \href{https://arxiv.org/abs/1512.05815}{arXiv:1512.05815 (2015)}.

\bibitem{Luo2016Tilt}
W. Luo and T. Chakraborty, Tilt-induced phase transitions in
even-denominator fractional quantum Hall states at the ZnO interface,
\href{https://doi.org/10.1103/PhysRevB.94.161101}{Phys. Rev. B \textbf{94}, 161101(R) (2016)}.

\bibitem{Luo2017}
W. Luo and T. Chakraborty, Pfaffian state in an electron gas with small
Landau level gaps,
\href{https://doi.org/10.1103/PhysRevB.96.081108}{Phys. Rev. B \textbf{96}, 081108(R) (2017)}.

\bibitem{Luo2021}
W. Luo, S. Peng, H. Wang, Y. Zhou, and T. Chakraborty,
Stability of even-denominator fractional quantum Hall states in
systems with strong Landau-level mixing,
\href{https://doi.org/10.1103/PhysRevB.104.L161302}{Phys. Rev. B \textbf{104}, L161302 (2021)}.

\bibitem{Luo2022}
W. Luo, W. Zhang, Y. Hu, and H. Wang,
Phase transitions and topological properties of the $5/2$ quantum Hall
states with strong Landau-level mixing,
\href{https://doi.org/10.1103/PhysRevB.106.245142}{Phys. Rev. B \textbf{106}, 245142 (2022)}.

\bibitem{Luo2024}
W. Luo, M. Abdulwahab, X. Liu, and H. Wang,
$5/2$ fractional quantum Hall state in GaAs with Landau level mixing,
\href{https://doi.org/10.1103/PhysRevB.110.085428}{Phys. Rev. B \textbf{110}, 085428 (2024)}.

\bibitem{Singh2024}
S. K. Singh, C. Wang, C. T. Tai, C. S. Calhoun,
K. A. Villegas Rosales, P. T. Madathil, A. Gupta, K. W. Baldwin,
L. N. Pfeiffer, and M. Shayegan, Topological phase transition between Jain
states and daughter states of the $\nu=1/2$ fractional quantum Hall state,
\href{https://doi.org/10.1038/s41567-024-02517-w}{Nat. Phys. \textbf{20}, 1247 (2024)}.

\bibitem{Tsukazaki2010}
A. Tsukazaki, S. Akasaka, K. Nakahara, Y. Ohno, H. Ohno, D. Maryenko, A. Ohtomo, and M. Kawasaki,
Observation of the fractional quantum Hall effect in an oxide,
\href{https://doi.org/10.1038/nmat2874}{Nat. Mater. \textbf{9}, 889 (2010)}.

\bibitem{Falson2015}
J. Falson, D. Maryenko, B. Friess, D. Zhang, Y. Kozuka,
A. Tsukazaki, J. H. Smet, and M. Kawasaki,
Even-denominator fractional quantum Hall physics in ZnO,
\href{https://doi.org/10.1038/nphys3259}{Nat. Phys. \textbf{11}, 347 (2015)}.

\bibitem{Falson2018}
J. Falson, D. Tabrea, D. Zhang, I. Sodemann, Y. Kozuka, A. Tsukazaki, M. Kawasaki, K. von Klitzing, and J. H. Smet,
A cascade of phase transitions in an orbitally mixed half-filled Landau level,
\href{https://doi.org/10.1126/sciadv.aat8742}{Sci. Adv. \textbf{4}, eaat8742 (2018)}.

\bibitem{FalsonReview2018}
J. Falson and M. Kawasaki,
A review of the quantum Hall effects in MgZnO/ZnO heterostructures,
\href{https://doi.org/10.1088/1361-6633/aaa978}{Rep. Prog. Phys. \textbf{81}, 056501 (2018)}.

\bibitem{DasSarmaMadhukar1981}
S. Das Sarma and A. Madhukar,
Collective modes of spatially separated, two-component, two-dimensional plasma in solids,
\href{https://doi.org/10.1103/PhysRevB.23.805}{Phys. Rev. B \textbf{23}, 805 (1981)}.

\bibitem{DasSarma1984}
S. Das Sarma,
Quantum size effects on the plasma dispersion in quasi-two-dimensional electron systems,
\href{https://doi.org/10.1103/PhysRevB.29.2334}{Phys. Rev. B \textbf{29}, 2334(R) (1984)}.

\bibitem{Haldane1985}
F. D. M. Haldane,
Many-particle translational symmetries of two-dimensional electrons at rational Landau-level filling,
\href{https://doi.org/10.1103/PhysRevLett.55.2095}{Phys. Rev. Lett. \textbf{55}, 2095 (1985)}.

\bibitem{RezayiHaldane2000}
E. H. Rezayi and F. D. M. Haldane,
Incompressible paired Hall state, stripe order, and the composite fermion liquid phase in half-filled Landau levels,
\href{https://doi.org/10.1103/PhysRevLett.84.4685}{Phys. Rev. Lett. \textbf{84}, 4685 (2000)}.

\bibitem{Levin2007}
M. Levin, B. I. Halperin, and B. Rosenow,
Particle-hole symmetry and the Pfaffian state,
\href{https://doi.org/10.1103/PhysRevLett.99.236806}{Phys. Rev. Lett. \textbf{99}, 236806 (2007)}.

\bibitem{Lee2007}
S.-S. Lee, S. Ryu, C. Nayak, and M. P. A. Fisher,
Particle-hole symmetry and the $\nu=5/2$ quantum Hall state,
\href{https://doi.org/10.1103/PhysRevLett.99.236807}{Phys. Rev. Lett. \textbf{99}, 236807 (2007)}.

\bibitem{Shabani2013}
J. Shabani, Y. Liu, M. Shayegan, L. N. Pfeiffer, K. W. West, and K. W. Baldwin,
Phase diagrams for the stability of the $\nu=1/2$ fractional quantum Hall effect in electron systems confined to symmetric, wide GaAs quantum wells,
\href{https://doi.org/10.1103/PhysRevB.88.245413}{Phys. Rev. B \textbf{88}, 245413 (2013)}.

\bibitem{Zhao2021}
T. Zhao, W. N. Faugno, S. Pu, A. C. Balram, and J. K. Jain,
Origin of the $\nu=1/2$ fractional quantum Hall effect in wide quantum wells,
\href{https://doi.org/10.1103/PhysRevB.103.155306}{Phys. Rev. B \textbf{103}, 155306 (2021)}.

\bibitem{Levin2009}
M. Levin and B. I. Halperin, Collective states of non-Abelian
quasiparticles in a magnetic field,
\href{https://doi.org/10.1103/PhysRevB.79.205301}{Phys. Rev. B \textbf{79}, 205301 (2009)}.

\bibitem{Yutushui2025}
M. Yutushui, A. Dey, and D. F. Mross,
The numerical case for identifying paired quantum Hall phases by their daughters,
\href{https://arxiv.org/abs/2508.14162}{arXiv:2508.14162} (2025).

\bibitem{Jain1989}
J. K. Jain,
Composite-fermion approach for the fractional quantum Hall effect,
\href{https://doi.org/10.1103/PhysRevLett.63.199}{Phys. Rev. Lett. \textbf{63}, 199 (1989)}.


\bibitem{DasSarma2026}
S. Das Sarma,
Fractional quantum Hall effect at $\nu=1/2$ in wide GaAs quantum wells:
Subband structure, exact diagonalization, and the magnitude of the gap,
arXiv:2611.01885 (2026).


\bibitem{LiHaldane2008}
H. Li and F. D. M. Haldane,
Entanglement spectrum as a generalization of entanglement entropy: Identification of topological order in non-Abelian fractional quantum Hall effect states,
\href{https://doi.org/10.1103/PhysRevLett.101.010504}{Phys. Rev. Lett. \textbf{101}, 010504 (2008)}.

\bibitem{Perkovic2026}
D. Perkovi\'c, Z. Wang, and S. H. Simon,
Escaping the Composite Fermi Sea: An Incompressible State at Half Filling in Graphene's Lowest Landau Level,
\href{https://arxiv.org/abs/2610.03921}{arXiv:2610.03921} (2026).

\end{thebibliography}
\end{document}